\documentclass[lettersize,journal]{IEEEtran}
\usepackage[T1]{fontenc}
\usepackage[utf8]{inputenc}
\usepackage{cite}
\usepackage{textcomp}
\usepackage{stfloats}
\usepackage{url}
\usepackage{amsmath,amsfonts,amssymb}
\usepackage{graphicx}
\usepackage{booktabs}
\usepackage{tabularx}
\usepackage{array}
\usepackage{xcolor}
\usepackage{tikz}
\usepackage{float}
\usetikzlibrary{shapes.geometric,arrows.meta,calc}
\usepackage[hidelinks]{hyperref}
\begin{document}

\title{Quality-Aware Formal Verification of LLM-Generated RTL Assertions}
\author{Ramesh Krishnamurthy, Danial Chitnis, and Themis Prodromakis%
\thanks{The authors are with the School of Engineering, The University of
Edinburgh, Edinburgh, United Kingdom. Corresponding author: Ramesh
Krishnamurthy (e-mail: \href{mailto:rkrishn3@ed.ac.uk}{rkrishn3@ed.ac.uk}).
A preliminary version of this work was accepted at SBCCI 2026~\cite{sbcci2026}.}}
\markboth{IEEE Design \& Test, Manuscript Submitted for Review}%
{Krishnamurthy \MakeLowercase{\textit{et al.}}: Quality-Aware Formal Verification of LLM-Generated RTL Assertions}
\maketitle

\begin{abstract}

Large language models (LLMs) now draft assertions for register-transfer-level (RTL) designs in seconds, but a passing formal check does not establish whether an assertion adequately captures the intended design behavior. This article presents a three-component framework for building trust in LLM-generated assertions. Mutation testing exposes gaps in assertion coverage and guides refinement. RTL structure provides an early solver recommendation. When a check fails, an LLM drafts an explanation of the failing trace, and the engineer checks its claims against the evidence. In a Serial Peripheral Interface (SPI) controller, two harness revisions increased the effective mutation kill rate from 66.7\% to 88.9\%, and additional mutations exposed a design--specification mismatch. Across thirteen designs, nine achieved the 85\% target under their respective mutation campaigns. Survivor diagnosis distinguished harness deficiencies from limitations of the mutant sets and verification conditions. Solver choice affected runtime by more than a factor of 50.

\end{abstract}


\section{Introduction}\label{sec:intro}

\IEEEPARstart{B}{ounded} formal verification checks whether an assertion can fail within a specified number of clock steps under given input assumptions. A passing check does not establish that the assertion captures the intended requirement, that the assumptions permit relevant input scenarios, or that the bound is sufficient. Large language models (LLMs) now draft assertions from specifications in seconds~\cite{assertllm,bridgingrtl}, faster than engineers can assess their adequacy. Assertion adequacy must therefore be measured, not assumed.

Our earlier study~\cite{sbcci2026} introduced a quality-aware framework that complements assertion generation. Mutation-guided refinement (MGR) introduces controlled RTL faults to assess assertion adequacy and guide refinement. Architecture-aware solver selection recommends a solver from RTL structure before verification begins. Causal narrative synthesis (CNS) uses an LLM to explain a failing trace, and the engineer validates each claim against the trace. The framework uses the open-source Yosys and SymbiYosys tools~\cite{sby_docs}.

This article presents an end-to-end serial peripheral interface (SPI) controller case study, including a design--specification discrepancy exposed by additional mutations. It extends MGR to six additional designs, diagnoses surviving mutants, and evaluates solver recommendations on eleven workloads to examine the influence of properties and input timing. We draw practical lessons for engineers using the framework.

\section{Background}\label{sec:background}

This section introduces the formal verification concepts underlying
the framework.

\subsection{Assertions and Bounded Verification}

An assertion specifies a condition that a design must satisfy, such
as ``the busy flag is low after reset.'' The assertions, assumptions
on legal inputs and reset behavior, and any auxiliary verification
logic together form a \emph{harness}. A bounded model checker (BMC)
searches for an input sequence that violates an assertion within a
fixed number of clock steps, known as the \emph{bound}~\cite{biere99bmc}.
If the checker finds a violation, it returns a \emph{counterexample}: a trace
of inputs and signal values that the engineer can replay and analyze.
Otherwise, a completed check returns a pass, establishing that no
violation exists within the specified bound.

Three conditions can limit the significance of a passing result.
First, the bound may be insufficient: if a core produces its result
41 clock cycles after receiving an input, a 40-step bound cannot
verify that result. Second, overly restrictive assumptions may
exclude relevant input scenarios, potentially causing an assertion
to hold vacuously~\cite{beer2001vacuity}. Third, an assertion may be
correct but incomplete, for example, by comparing only four bits of
an eight-bit register. In all three cases, the checker may report
a pass despite inadequate verification. Cover statements help assess
the reachability of relevant events under the harness assumptions.
A cover statement asks the solver to find a trace that reaches a
specified event within the bound.

\subsection{Mutation Testing and Mutant Classification}

Mutation testing measures the ability of a harness to detect
injected faults~\cite{mutation_jia}. The mutation tool makes a small, deliberate change to a copy of
the RTL, such as replacing an AND operation with an OR. The modified
design is a \emph{mutant}. We then check the mutant using the harness. If an assertion
fails, the mutant is \emph{killed}. If all assertions pass within
the bound, the mutant \emph{survives}. Two additional outcomes
provide no conclusive detection result: the solver may reach its
time limit (a \emph{timeout}), or the modified RTL may fail to
produce a valid circuit (an \emph{invalid} mutant).

A surviving mutant can have four explanations. First, the harness
may fail to detect a genuine fault. Second, the mutant may be
\emph{equivalent}: its observable behavior matches that of the
original design for every input sequence. Third, an assumption
may mask the effect of the mutation. For example, an assumption
may permit only one byte to be in flight at a time. If the mutation changes behavior only for inputs that an assumption
excludes, the checker cannot observe its effect.
Fourth, the mutation may affect behavior only beyond the
verification bound. Distinguishing these cases is essential to
determining whether assertion refinement, a revision of the
verification setup, or no further action is warranted.

A formal equivalence check or identical synthesized logic can
establish equivalence. Simulation can provide supporting evidence
at lower computational cost: if sampled inputs reveal no differences,
the results are consistent with equivalence. However, a rare input
that distinguishes the circuits may never be sampled. We therefore distinguish
\emph{argued} equivalence from \emph{proven} equivalence.

A simple counter illustrates why surviving mutants matter.
Suppose a counter must assert \texttt{done} when the count reaches 10.
The harness contains one assertion: \texttt{done} must remain low
while the count is below 10. This assertion prevents premature
activation but does not require \texttt{done} to become high.
A mutant that changes the comparison from 10 to 11 delays
activation by one count, yet the assertion still passes. A mutant
that never asserts \texttt{done} would also survive. These survivors
expose a gap in assertion coverage: an additional assertion must
require \texttt{done} to be high when the count reaches 10.
In contrast, a mutant that replaces \texttt{count + 1} with
\texttt{1 + count} also survives, but is functionally equivalent
to the original design.

\subsection{Solver Selection and Counterexample Interpretation}

Yosys converts the RTL and the harness into a circuit model.
SymbiYosys coordinates the bounded check: the verification engine
unrolls the model over the specified bound and encodes it for a
satisfiability modulo theories (SMT) solver~\cite{sby_docs}.
The solver determines whether an admissible input sequence can
violate an assertion within the bound. We use four open-source
SMT solvers: Yices, Bitwuzla, Z3, and CVC5. These solvers employ
different reasoning and search strategies. No single solver
consistently outperforms the others across all workloads, and
differences in runtime can substantially affect verification cost.

When a check fails, the resulting counterexample provides a trace
of signal values leading to the assertion violation. An LLM can
translate this trace into a human-readable explanation. However,
a seemingly plausible explanation may refer to signals, events,
or causal relationships unsupported by the trace. We therefore treat the explanation as a set of claims and check
each against the trace evidence.

\section{Related Work}\label{sec:related}

Recent work on LLM-assisted formal verification has focused
primarily on assertion generation and evaluation. AssertLLM employs
multiple LLMs to generate assertions from design
specifications~\cite{assertllm}. AssertLLM2 evaluates generated
assertions in terms of syntactic validity, formal provability,
coverage, and mutation-based bug detection~\cite{assertllm2}.
NeuroAssertion combines formal trace generation with LLM-assisted
refinement to improve assertion coverage~\cite{neuroassertion}.
Thangellamudi and Dinakarrao investigate the use of LLMs to bridge
RTL designs and assertion generation~\cite{bridgingrtl}.

Our framework complements these approaches by focusing on the
adequacy of generated assertions, the computational cost of
verification, and the interpretation of verification failures.
Rather than using mutation testing solely as an evaluation metric,
the framework diagnoses surviving mutants and uses the resulting
evidence to guide harness refinement. In the SPI case study,
expected behavior is derived independently from the design
specification~\cite{opencores_spi}. The framework also combines solver selection and
counterexample interpretation with mutation-guided refinement.

MachSMT~\cite{machsmt} employs machine learning to recommend
solvers based on features extracted from an SMT formula.
In contrast, our approach uses structural characteristics of
the RTL design to recommend a solver before the corresponding
SMT formula is constructed, providing engineers with an early, interpretable starting point for solver selection.

\section{Proposed Framework}\label{sec:loop}

\begin{figure*}[!t]
\centering
%
\def\topshift{0.35}
\def\spifgap{0.55}
\def\gapa{0.85}
\def\gapb{0.65}
\def\xr{12.8}
\def\xo{13.4}
\resizebox{\textwidth}{!}{%
\begin{tikzpicture}[
  font=\sffamily\small,
  box/.style={draw=black!75, line width=0.6pt, rounded corners=2pt, align=center,
    fill=white, inner xsep=3pt, inner ysep=2pt},
  stage/.style={box, fill=teal!8},
  assume/.style={box, draw=black!55, dashed, fill=black!5, align=left},
  pass/.style={box, fill=green!10, draw=green!40!black},
  fail/.style={box, fill=red!10, draw=red!60!black, line width=0.9pt},
  hl/.style={fill=orange!40, draw=orange!70!black, line width=0.9pt},
  dec/.style={diamond, draw=black!75, line width=0.6pt, fill=yellow!10, align=center, inner sep=1pt},
  cell/.style={draw=black!70, minimum width=0.5cm, minimum height=0.45cm, inner sep=0pt, font=\ttfamily\small},
  lbl/.style={align=left, inner sep=1pt},
  ptitle/.style={font=\sffamily\bfseries\small, anchor=west, inner sep=0pt},
  edge/.style={-{Stealth[length=2mm]}, draw=black!80, line width=0.6pt},
  retedge/.style={-{Stealth[length=2.2mm]}, draw=black, line width=0.9pt}
]

\pgfmathsetmacro{\sone}{5.0+0.9}
\pgfmathsetmacro{\stwo}{5.0+1.8+\gapa+1.4}
\pgfmathsetmacro{\sthree}{5.0+1.8+\gapa+2.8+\gapa+0.75}
\pgfmathsetmacro{\rone}{5.0+1.05}
\pgfmathsetmacro{\rtwo}{5.0+2.1+\gapb+0.95}
\pgfmathsetmacro{\rthree}{5.0+2.1+\gapb+1.9+\gapb+1.25}
\pgfmathsetmacro{\chkx}{(5.0+\xr)/2}
\pgfmathsetmacro{\chkw}{\xr-5.0}

\node[ptitle] at (0,{10.7+\topshift}) {1\quad Requirement and RTL};
\node[lbl, anchor=west] at (0,{10.25+\topshift}) {SPSR register, reset \texttt{0x05}};
\foreach \k/\b in {0/7,1/6,2/5,3/4,4/3,5/2,6/1,7/0} {
  \node[lbl] at ({0.25+0.5*\k},{9.8+\topshift}) {\b};
}
\node[cell, hl] at (0.25,{9.3+\topshift}) {0};
\foreach \k/\v in {1/0,2/0,3/0,4/0,5/1,6/0,7/1} {
  \node[cell] at ({0.25+0.5*\k},{9.3+\topshift}) {\v};
}
\node[lbl, anchor=west] at (0,{9.3+\topshift-\spifgap}) {\textbf{spif}: bit 7, interrupt flag};

\node[box, text width=4.2cm, minimum width=4.4cm, minimum height=2.2cm] (harness) at (2.2,7.5) {%
  \textbf{Harness}\\[1pt]
  \textit{Assumption:} reset low at steps 0--1\\
  \textit{Assertion A2:} masks \texttt{dat\_o} with \texttt{8'h0F}, so \colorbox{orange!40}{bit 7 (spif)} is not compared};

\node[box, text width=4.2cm, minimum width=4.4cm, minimum height=1.1cm] (rtl) at (2.2,5.2) {%
  \textbf{Original RTL, lines 177--178}\\
  \texttt{if (\textasciitilde spe)}\\
  \texttt{\ \ spif <= \#1 1'b0;}};

\node[lbl, anchor=north west, text width=4.4cm] at (0,4.2) {%
  The specification gives the full byte.\\
  Revise A2 to \texttt{dat\_o == 8'h05}.};

\node[ptitle] at (5.0,{10.7+\topshift}) {2\quad Solver selection};
\node[stage, text width=1.8cm, minimum width=1.8cm, minimum height=1.45cm] (s1) at (\sone,{9.3+\topshift}) {%
  \textbf{RTL profile}\\recommends Yices};
\node[stage, text width=2.8cm, minimum width=2.8cm, minimum height=1.45cm] (s2) at (\stwo,{9.3+\topshift}) {%
  \textbf{Timing trial}\\Bitwuzla: 18.4 s\\Yices: over 120 s};
\node[stage, text width=1.5cm, minimum width=1.5cm, minimum height=1.45cm] (s3) at (\sthree,{9.3+\topshift}) {%
  \textbf{Used}\\Bitwuzla};

\node[ptitle] at (5.0,6.8) {3\quad Check both designs};
\node[box, fill=black!4, line width=0.8pt, minimum width=\chkw cm, minimum height=0.8cm] (checker) at (\chkx,7.5) {%
  \textbf{Bounded check}, SymbiYosys, $k=80$\\solver: Bitwuzla (measured)};

\node[box, text width=2.1cm, minimum width=2.1cm, minimum height=1.3cm] (lo) at (\rone,5.95) {%
  \textbf{Original RTL}\\clears spif};
\node[pass, text width=1.9cm, minimum width=1.9cm, minimum height=1.3cm] (fo) at (\rtwo,5.95) {%
  \textbf{Four-bit A2}\\PASS};
\node[pass, text width=2.5cm, minimum width=2.5cm, minimum height=1.3cm] (ro) at (\rthree,5.95) {%
  \textbf{Revised check}\\PASS};

\node[box, text width=2.1cm, minimum width=2.1cm, minimum height=1.3cm] (lm) at (\rone,4.35) {%
  \textbf{Mutant M023}\\sets spif};
\node[pass, text width=1.9cm, minimum width=1.9cm, minimum height=1.3cm] (fm) at (\rtwo,4.35) {%
  \textbf{Four-bit A2}\\PASS, survives};
\node[fail, text width=2.5cm, minimum width=2.5cm, minimum height=1.3cm] (rm) at (\rthree,4.35) {%
  \textbf{Revised check}\\FAIL, step 2\\\colorbox{orange!40}{bit 7 = 1}};

\node[dec, minimum width=3.0cm, minimum height=1.4cm] (dec) at (6.0,2.5) {\textbf{Harness}\\gap?};
\node[box, text width=6.6cm, minimum width=6.6cm, minimum height=1.2cm] (doc) at (6.0,0.6) {%
  \textbf{Document why it survived}\\
  equivalent, masked by an assumption,\\
  or beyond the bound};

\node[ptitle] at (\xo,{10.7+\topshift}) {4\quad Trace explanation};
\node[lbl, anchor=west] at (\xo,{10.15+\topshift}) {Expected \texttt{0x05} (reset value)};
\node[cell, hl] at ({\xo+0.3},{9.6+\topshift}) {0};
\foreach \k/\v in {1/0,2/0,3/0,4/0,5/1,6/0,7/1} {
  \node[cell] at ({\xo+0.3+0.6*\k},{9.6+\topshift}) {\v};
}
\node[lbl, anchor=west] at (\xo,{9.05+\topshift}) {Returned \texttt{0x85} at step 2};
\node[cell, hl] at ({\xo+0.3},{8.5+\topshift}) {1};
\foreach \k/\v in {1/0,2/0,3/0,4/0,5/1,6/0,7/1} {
  \node[cell] at ({\xo+0.3+0.6*\k},{8.5+\topshift}) {\v};
}
\node[lbl, anchor=west] at (\xo,{7.85+\topshift}) {\textbf{Trace, mutant M023}};
\node[box, minimum width=1.3cm, minimum height=0.6cm, inner xsep=1pt] (t1) at ({\xo+0.65},{7.25+\topshift}) {Step 1};
\node[box, minimum width=1.6cm, minimum height=0.6cm, inner xsep=1pt] (t1a) at ({\xo+2.3},{7.25+\topshift}) {\texttt{spe=0}};
\node[box, hl, minimum width=2.0cm, minimum height=0.6cm, inner xsep=1pt] (t1b) at ({\xo+4.25},{7.25+\topshift}) {\texttt{spif=1}};
\node[box, minimum width=1.3cm, minimum height=0.6cm, inner xsep=1pt] (t2) at ({\xo+0.65},{6.45+\topshift}) {Step 2};
\node[box, minimum width=1.6cm, minimum height=0.6cm, inner xsep=1pt] (t2a) at ({\xo+2.3},{6.45+\topshift}) {\texttt{p\_adr=1}};
\node[box, hl, minimum width=2.0cm, minimum height=0.6cm, inner xsep=1pt] (t2b) at ({\xo+4.25},{6.45+\topshift}) {\texttt{dat\_o=0x85}};

\draw[black!75, rounded corners=2pt] (\xo,1.2) rectangle ({\xo+5.2},5.9);
\node[lbl, anchor=north west, text width=4.9cm] at ({\xo+0.15},5.8) {%
  \textbf{Explain the failure (CNS)}\\[2pt]
  The prompt gives assertion A2, the edit, the trace, and the failing step.\\[4pt]
  \textit{Explanation (paraphrased):} the disabled controller sets \texttt{spif}; one clock later the registered output carries the wrong bit.\\[4pt]
  \textit{Check against trace:} the signal path agrees, and the suggested label does not fit.};

\draw[edge] (harness.east) -- (checker.west);
\draw[edge] (s1.east) -- (s2.west);
\draw[edge] (s2.east) -- (s3.west);
\draw[edge] (s3.south) -- (s3.south |- checker.north);
\draw[edge] (lo.east) -- (fo.west);
\draw[edge] (fo.east) -- (ro.west);
\draw[edge] (lm.east) -- (fm.west);
\draw[edge] (fm.east) -- (rm.west);
\draw[edge] (rm.east) -- (\xo,4.35);
\draw[edge] (fm.south) -- (fm.south |- dec.east) -- (dec.east);
\node[lbl, anchor=west] at ($(fm.south |- dec.east)+(0.15,0.6)$) {survivor};
\draw[edge] (dec.south) -- (doc.north);
\node[lbl, anchor=west] at (6.15,1.5) {no};
\draw[retedge] (dec.west) -- (-0.3,2.5) -- (-0.3,7.5) -- (harness.west);
\node[lbl] at (3.9,2.75) {yes};

\end{tikzpicture}%
}
\caption{Applying the framework to one SPI status bit. (1) The specification
requires reset value \texttt{0x05}; the first harness checks only four bits.
(2) A timing trial determines which solver to use. (3) Mutant M023 sets bit~7
(\texttt{spif}) while the controller is disabled. Only the revised check, which
compares all eight bits, detects M023. (4) An LLM explains the failing trace and the engineer checks the explanation.}
\label{fig:workflow}
\end{figure*}
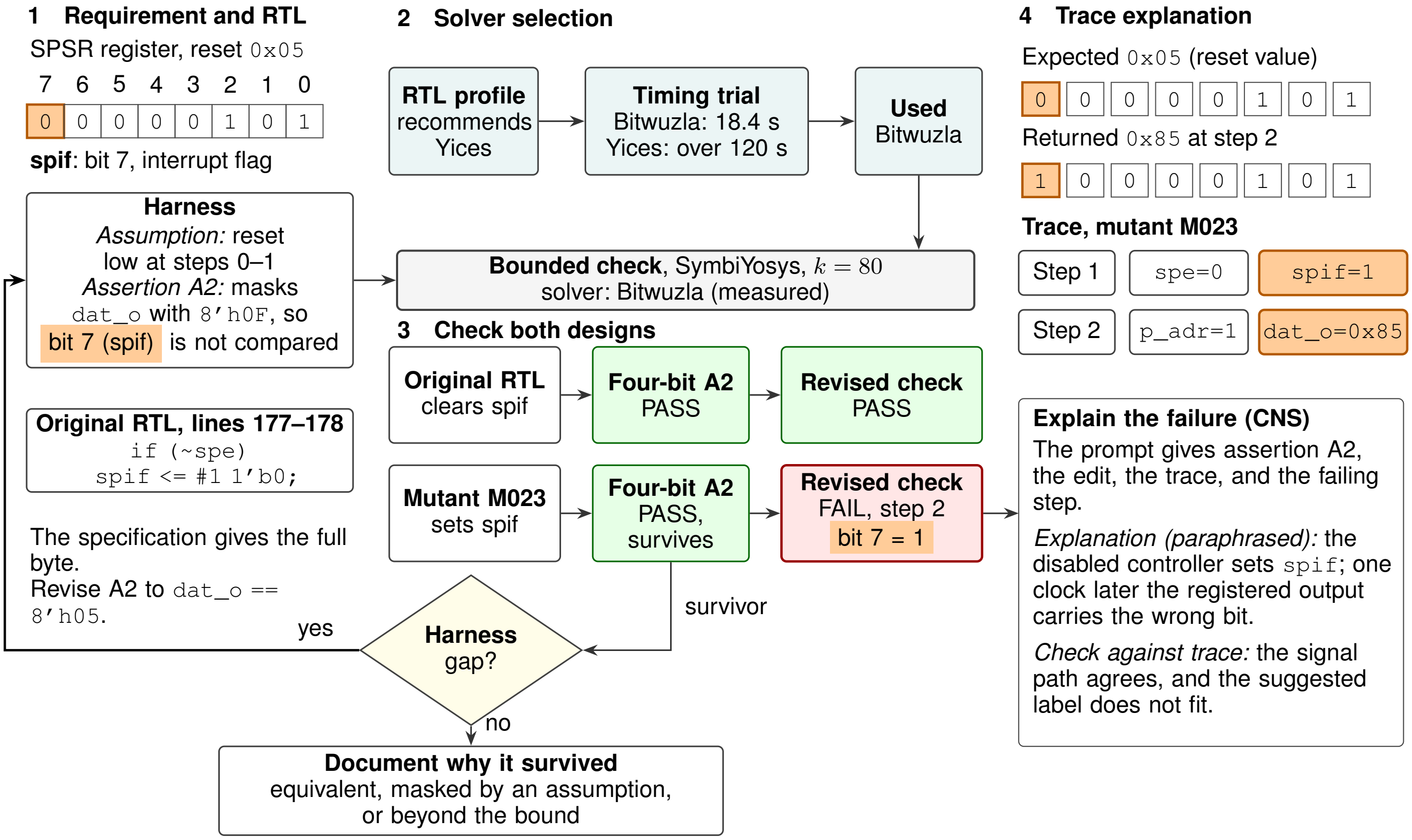

The framework starts with a harness that an LLM generates from the specification. For initial harness generation in the new experiments, we used Claude Haiku 5.5 (Anthropic) and GPT-6.2 (OpenAI). The framework assesses and improves the harness rather than replacing the assertion generator. Figure~\ref{fig:workflow} illustrates its three components using an SPI status bit, examined in Section~\ref{sec:spi}.

\subsection{Mutation-Guided Refinement (MGR)}

MGR first checks that all assertions pass on the original design and cover statements confirm reachability of relevant design behaviors within the bound. Before sampling mutants, it excludes edits that cannot affect the elaborated design (e.g., comments, simulation delays, and preprocessor-inactive code). We check each mutant using the same harness, bound, and solver.

Let $N_{\mathrm{K}}$, $N_{\mathrm{S}}$, and $N_{\mathrm{T}}$ denote the numbers of killed, surviving, and timed-out mutants, respectively. The \emph{effective mutation kill rate} is
\begin{equation}\label{eq:rho}
  \rho_{\mathrm{eff}} =
  \frac{N_{\mathrm{K}}}
  {N_{\mathrm{K}} + N_{\mathrm{S}} + N_{\mathrm{T}}}.
\end{equation}
Invalid mutants yield no verdict and are excluded. Timeouts remain in the denominator to avoid overstating fault detection. If $N_{\mathrm{E}}$ survivors are proven equivalent to the original design, the adjusted effective mutation kill rate is
\begin{equation}\label{eq:rhoneq}
  \rho^{\neq}_{\mathrm{eff}} =
  \frac{N_{\mathrm{K}}}
  {N_{\mathrm{K}} + N_{\mathrm{S}} +
   N_{\mathrm{T}} - N_{\mathrm{E}}}.
\end{equation}

We diagnose each survivor as described in Section~\ref{sec:background}. When a survivor exposes a gap, the LLM proposes a harness revision. The engineer checks that the revised harness passes on the original design, reruns the same mutants, and records which assertions detect previously surviving mutants.

The refinement loop targets $\rho_{\mathrm{eff}} \geq 0.85$, rather than 100\%, which may be unattainable with equivalent mutants. We retain the 85\% target for comparability with the earlier study, where refined harnesses achieved 90--100\%~\cite{sbcci2026}.

\subsection{Architecture-Aware Solver Selection}

Before constructing the SMT formula, we extract five structural metrics from Yosys statistics after \texttt{proc} (converting procedural code into logic and registers) and \texttt{opt} (removing redundant logic):
\begin{itemize}
\item $D_{\mathrm{A}}$, the fraction of arithmetic and comparison cells;
\item $D_{\mathrm{M}}$, the fraction of multiplexer cells;
\item $W_{\mathrm{norm}}$, the mean internal word width divided by 64;
\item $D_{\mathrm{R}}^{\mathrm{norm}}$, the number of memory bits divided by $2^{20}$;
\item $I_{\mathrm{C}}$, the ratio of port bits to wire bits.
\end{itemize}

Our earlier study~\cite{sbcci2026} combined these metrics into a composite architectural profile score, $\chi = D_{\mathrm{A}} W + D_{\mathrm{M}} + D_{\mathrm{R}}/I_{\mathrm{C}}$. Here, each rule uses the metrics directly, allowing engineers to inspect the rationale for each recommendation. The first applicable rule in Table~\ref{tab:rules} determines the recommended solver.

\begin{table}[H]
\centering
\caption{Ordered Solver-Recommendation Rules}
\label{tab:rules}
\begin{tabularx}{\columnwidth}{@{}cXl@{}}
\toprule
\# & Condition & Solver\\
\midrule
1 & $W_{\mathrm{norm}} > 0.50$ (wide datapath) & Bitwuzla\\
2 & $D_{\mathrm{M}} > 0.35$ (multiplexer-intensive) & Yices\\
3 & $I_{\mathrm{C}} > 0.35$ and $W_{\mathrm{norm}} < 0.10$ & Bitwuzla\\
4 & $D_{\mathrm{A}} > 0.30$ and $W_{\mathrm{norm}} < 0.25$ & Yices\\
5 & $D_{\mathrm{R}}^{\mathrm{norm}} > 0.30$ (memory-intensive) & Yices\\
6 & Otherwise (default) & Yices\\
\bottomrule
\end{tabularx}
\end{table}

\subsection{Causal Narrative Synthesis (CNS)}
\label{sec:cns}

When a check fails, CNS provides an LLM with the failing assertion, the RTL mutation or suspected RTL lines, a compact waveform segment, and the failing step from the solver log. The LLM generates a concise, human-readable explanation, and the engineer checks each claim against the counterexample. An explanation is \emph{faithful} when it correctly identifies the failing step, relevant signals, and nature of the failure, without unsupported claims~\cite{sbcci2026}.

\section{SPI Controller Case Study}\label{sec:spi}

The OpenCores SPI master core transfers bytes between a processor and a peripheral, one bit at a time, using a serial clock (SCK)~\cite{opencores_spi}. Its status register (SPSR) has a specified reset value of \texttt{0x05} (binary \texttt{00000101}): both queues are empty and the interrupt flag (bit~7) is clear. An LLM generated the initial harness from the specification. All checks used an 80-step bound.

\subsection{Initial Harness and Surviving Mutants}

The initial harness passed on the original design in 17~s. Of the 20 mutants, two were invalid. The harness killed 12 of the remaining 18, yielding an effective mutation kill rate of 66.7\%. Four of the six surviving mutants motivated harness refinement.

\begin{itemize}
\item \emph{M055 and M011: failure to complete a transfer.} A counter divides the system clock to generate SCK. M055 modifies the counter's stopping condition, causing it to wrap around and halting SCK. M011 makes the transmit queue appear empty, preventing
the controller from initiating a transfer. The assertions checked signal values but did not require a transfer to complete, so both mutants survived.

\item \emph{M023: incorrect interrupt flag after reset.} When the controller is disabled, the interrupt flag (bit~7) should remain clear (Figure~\ref{fig:workflow}, panel~1). M023 sets this flag to 1, causing the status register to return
\texttt{0x85} instead of \texttt{0x05}. However, the reset assertion (A2) compared only the lower four bits using the mask \texttt{8'h0F}, leaving bit~7 unchecked. The mutant therefore survived despite violating the specified reset behavior.

\item \emph{M054: a mutation masked by an assumption.}
M054 modifies the condition that allows the clock counter to count down. At the fastest clock rate, the counter remains at zero, and the mutation has no observable effect. At slower clock rates, however, the mutation causes SCK to stall. To limit verification runtime, the initial harness permitted only the fastest clock rate, thereby masking the effect of the mutation.
\end{itemize}

We did not refine the harness for the remaining two survivors. We proved one, which modifies an unused signal, equivalent to the original design. The other modifies the transmit-queue full flag, which cannot become active under the assumption that the host sends only one byte at a time.

\subsection{Mutation-Guided Harness Refinement}

In round 2, we revised A2 to compare all eight status bits against \texttt{0x05} and added a progress assertion requiring an accepted byte to reach its eighth SCK rising edge within 20 system clock cycles. This killed M055, M011, and M023, increasing the effective mutation kill rate to 83.3\% (15 of 18). For M023, the four-bit assertion passes, whereas the full-byte assertion fails at step~2 in 0.78~s of runtime (Figure~\ref{fig:workflow}, panel~3).

In round 3, we allowed clock-division ratios of both 2 and 4, with progress deadlines of 20 and 36 system clock cycles, respectively. The revised harness killed M054 because its counter stalls at division by 4. The rate reached 88.9\% (16 of 18), exceeding the 85\% target. Excluding the proven equivalent survivor yields $\rho^{\neq}_{\mathrm{eff}} = 16/17 = 94.1\%$.

\subsection{Beyond the Mutation Kill Rate Threshold}\label{sec:threshold}

To assess the refined harness against faults not represented in the initial mutant set, we introduced two additional mutation classes and generated 18 new mutants. The first exchanges the behavior of two branches of a \texttt{case} statement, causing
one setting to select the behavior of another. The second shifts a bit slice, for example, causing the RTL to read bits 4 to 1 instead of bits 3 to 0. The round-3 harness killed only 6 of the 17 valid mutants (35.3\%).

Most surviving mutants swapped clock-division ratios assigned to different rate settings in the lookup table. Comparing the table with the specification revealed discrepancies in three of the twelve rate settings: the public RTL implements division ratios
of 8, 64, and 16, whereas the specification requires 16, 8, and 64, respectively. Simulation confirmed these discrepancies.

In round 4, we restored the specified division ratios using a compile-time switch (off by default to preserve the original build) and extended the harness to allow all legal clock rates. The effective mutation kill rate for the initial mutant set remained at 88.9\%, while that for the additional set increased to 64.7\% (11 of 17). Of the six mutants not killed, five exchange entries corresponding to division ratios of 128 or higher: three survived and two timed out. The remaining mutant is masked by the single-byte assumption.


Additional mutation classes can thus reveal verification gaps and design--specification discrepancies even after the target kill rate is reached.

\subsection{Counterexample Interpretation}

For M023, we supplied the CNS inputs described in
Section~\ref{sec:cns} in a separate Claude Sonnet 5.5 session, using a more recent model than in our earlier study.

Figure~\ref{fig:workflow}, panel~4, shows the counterexample: at step~1, the interrupt flag is set despite the controller being disabled, and at step~2, the status register returns \texttt{0x85} instead of the expected \texttt{0x05}. The explanation correctly identified the erroneous flag at step~1 and its propagation to the data output one step later, consistent with the one-step read latency. The trace supported all referenced signals and events.

The only discrepancy concerned failure classification: none of the predefined classes adequately captures unintended activation of a status flag. The LLM selected ``overflow-flag error,'' while acknowledging that none fit. This example illustrates CNS; our earlier study provides the quantitative accuracy assessment~\cite{sbcci2026}.

\subsection{Solver Recommendation and Performance}

On the round-3 harness, Bitwuzla finished in 24~s, whereas Yices, recommended by Table~\ref{tab:rules}, took approximately 1,400~s. Neither Z3 nor CVC5 returned a verdict within an hour. On the corrected design with the round-4 harness, only Bitwuzla finished within that limit (about 400~s).

Yices took more than 50 times as long as Bitwuzla in round 3, illustrating a limitation of RTL-only recommendations. Section~\ref{sec:evidence} extends the evaluation of MGR and solver recommendations beyond SPI.

\section{Experimental Results}\label{sec:evidence}

We report MGR results across thirteen designs and evaluate solver recommendations on eleven workloads. The framework code and experimental data are available
at \href{https://github.com/eelab-dev/EEdigits}{\texttt{github.com/EEdigits}}.

\subsection{Mutation-Guided Refinement}

Table~\ref{tab:mgr} reports seven designs from our earlier study~\cite{sbcci2026} and six additional designs. The earlier campaigns retained delay-only mutations; the new campaigns exclude edits that cannot affect the elaborated design before sampling. We report the earlier rates without recomputation, so the percentages are not directly comparable across campaigns. Nine designs reached the 85\% target across the two campaigns.

\begin{table}[H]
\centering
\caption{Best Effective Mutation Kill Rate per Design and
Diagnosis of Non-Killed Mutants}
\label{tab:mgr}
\begin{tabularx}{\columnwidth}{@{}lrcX@{}}
\toprule
Design & Rate & $\ge$85\% & Diagnosis\\
\midrule
\multicolumn{4}{@{}l}{\emph{Earlier study}}\\
UART receiver & 90.0\% & Yes & Stimulus-limited\\
UART (full) & 90.0\% & Yes & Not diagnosed\\
uP8 & 100.0\% & Yes & None\\
SHA3 & 100.0\% & Yes & None\\
SDRAM controller & 36.8\% & No & Not diagnosed\\
VGA LCD & 90.0\% & Yes & Delay-only edits\\
FFT 256 & 93.8\% & Yes & One inactive-branch edit\\
\midrule
\multicolumn{4}{@{}l}{\emph{This article}}\\
SPI controller & 88.9\% & Yes & Proven equivalent; masked\\
Signed divider & 85.0\% & Yes & 1 proven, 2 argued equivalent\\
Configurable CRC & 92.9\% & Yes & One argued equivalent\\
AES-128 & 53.3\% & No & Identical netlists; reset-masked\\
Cache data array & 50.0\% & No & All identical netlists\\
DarkRISCV core & 70.0\% & No & Mostly proven equivalent\\
\bottomrule
\end{tabularx}
\par\smallskip
{\footnotesize\raggedright Invalid mutants are excluded; equivalent survivors and timed-out mutants are retained in the denominator. ``Not diagnosed'' means no per-mutant diagnosis was recorded.
\par}
\end{table}

The initial mutation testing round revealed two common deficiencies in the signed divider and SPI harnesses. Neither contained a progress assertion, allowing mutations that stalled the design to survive. Both left values unchecked: the divider verified the remainder but not the quotient, while SPI checked only part of the status register. Addressing these deficiencies increased the effective mutation kill rate from 45.0\% to 85.0\% for the divider and from 66.7\% to 88.9\% for SPI. The configurable CRC core achieved 92.9\% with its initial harness, requiring no further refinement.


For the remaining three new designs, survivor diagnosis identified
no additional harness gaps. The non-killed mutants involved
equivalent mutations, structurally identical netlists, assumption
masking, or changes outside the specification. These lower rates
reflect limitations of the mutant sets and verification scope rather
than identified harness deficiencies. A second DarkRISCV mutant
sample yielded 45.0\%; across both samples, 14 of the 17 survivors
were proven equivalent.

With the additional mutation classes introduced in Section~\ref{sec:threshold}, the harnesses killed all valid mutants for the divider, cache data array, and AES-128 core. These results highlight the importance of mutant diversity and survivor diagnosis in determining whether further harness refinement is warranted.

\subsection{Evaluation of Solver Recommendations}

We tested the rules in Table~\ref{tab:rules}, developed on the earlier designs, on eleven workloads across the six new designs. Table~\ref{tab:selection} compares Yices, recommended for all six designs, with the fastest measured solver. Yices was fastest or tied on two workloads; Bitwuzla and Z3 were outright fastest on eight and one, respectively. Most timings come from single runs, so close rankings remain uncertain.

\begin{table}[H]
\centering
\caption{Runtime Comparison of the Recommended and Fastest
Measured Solvers (Seconds)}
\label{tab:selection}
\begin{tabularx}{\columnwidth}{@{}lXrl@{}}
\toprule
Design & Harness variant & Yices & Fastest\\
\midrule
SPI & Initial harness & T/O & Bitwuzla 15.5\\
Divider & Base & 2,741 & Bitwuzla 558\\
 & Restricted divisor & 189 & Bitwuzla 99\\
Cache & Full history & T/O & Bitwuzla 2,063\\
 & History-free & 40 & Bitwuzla 5\\
CRC & 16-bit window & 370 & Bitwuzla 14\\
 & 8-bit window & 63 & Bitwuzla 6\\
AES-128 & Single launch & 19 & Yices 19\\
 & Free launch timing & 2,123 & Z3 145\\
DarkRISCV & Reset operands & 6 & Three-way tie 6\\
 & Symbolic operands & 11 & Bitwuzla 6\\
\bottomrule
\end{tabularx}
\par\smallskip
{\footnotesize\raggedright T/O: no verdict within the time
limit of 120~s (SPI) or 3,600~s (others). The SPI runtime
differs from that in Figure~\ref{fig:workflow} (18.4~s),
which corresponds to a separate run of the same check.\par}

\end{table}

First, solver rankings depend on properties and harness timing as well as RTL. On AES-128, launching one block at step~1 favors Yices (19~s versus 47~s for Z3). Relaxing launch timing favors Z3 (145~s versus 2,123~s for Yices) on the same RTL.

Second, a suboptimal solver choice can be costly on demanding workloads. Yices, Bitwuzla, and Z3 each took 6~s on the simplest workload. On the divider, the Yices--Bitwuzla runtime difference grew from about 90~s with the restricted divisor to 2,200~s with the base harness.

Third, structural metrics can misrepresent the design: constant lookup tables in AES count as memory, submodule ports inflate the port-to-wire ratio, and gate-level arithmetic yields near-zero arithmetic density. Solver recommendations need to account for these limitations as well as the verification workload.

\section{Lessons and Outlook}\label{sec:lessons}

\emph{Verify progress as well as correctness.}
Assertions that check results may miss designs that never produce them. Both SPI and the signed divider exposed this deficiency. Progress assertions should require initiated operations to complete within their specified time limits.

\emph{A mutation kill rate threshold is a checkpoint.}
High rates can conceal assertion gaps; low rates can reflect limitations of the mutant set. Report survivor diagnoses with the rate to guide assertion refinement, assumption changes, bound extensions, or exclusion of mutants proven equivalent. Survivor analysis can also reveal design--specification discrepancies.

\emph{Solver choice is part of the verification plan.}
Changing harness assumptions altered solver rankings on the same RTL. RTL structure offers an interpretable starting point, but solver recommendations should also consider properties and temporal constraints.

Future work will incorporate property and input-timing features, evaluate recommendations on held-out designs, and repeat timings to assess run-to-run variation. We will compare assertions from different LLMs using diverse mutant sets, extend the CNS failure taxonomy with a class for unmatched failures, and test explanations on real verification regressions.

\section*{Acknowledgment}
This work was supported by UKRI through EPSRC for the AI Hub for Productive
Research and Innovation in Electronics (APRIL), grant EP/Y029763/1.

AI was used for initial harness generation (Claude Haiku 5.5 and GPT-6.2),
assertion refinement, and counterexample interpretation (Claude Sonnet 5.5
for the SPI case), as described in Sections~\ref{sec:loop}--\ref{sec:evidence}.
AI assistance was used during manuscript preparation for limited drafting support and language refinement. The authors verified all reported results, interpretations, and final wording.

\bibliographystyle{IEEEtran}
\bibliography{references}

\begin{thebibliography}{10}
\providecommand{\url}[1]{#1}
\csname url@samestyle\endcsname
\providecommand{\newblock}{\relax}
\providecommand{\bibinfo}[2]{#2}
\providecommand{\BIBentrySTDinterwordspacing}{\spaceskip=0pt\relax}
\providecommand{\BIBentryALTinterwordstretchfactor}{4}
\providecommand{\BIBentryALTinterwordspacing}{\spaceskip=\fontdimen2\font plus
\BIBentryALTinterwordstretchfactor\fontdimen3\font minus \fontdimen4\font\relax}
\providecommand{\BIBforeignlanguage}[2]{{%
\expandafter\ifx\csname l@#1\endcsname\relax
\typeout{** WARNING: IEEEtran.bst: No hyphenation pattern has been}%
\typeout{** loaded for the language `#1'. Using the pattern for}%
\typeout{** the default language instead.}%
\else
\language=\csname l@#1\endcsname
\fi
#2}}
\providecommand{\BIBdecl}{\relax}
\BIBdecl

\bibitem{sbcci2026}
R.~Krishnamurthy, D.~Chitnis, and T.~Prodromakis, ``Closing the loop on {LLM}-generated {RTL} assertions with quality-aware formal verification,'' in \emph{2026 39th {SBC/SBMicro/IEEE} Symposium on Integrated Circuits and Systems Design ({SBCCI})}.\hskip 1em plus 0.5em minus 0.4em\relax Sao Paulo, Brazil: IEEE, Aug. 2026, pp. 1--5.

\bibitem{assertllm}
\BIBentryALTinterwordspacing
Z.~Yan, W.~Fang, M.~Li, M.~Li, S.~Liu, Z.~Xie, and H.~Zhang, ``{AssertLLM}: Generating hardware verification assertions from design specifications via multi-{LLMs},'' in \emph{Proceedings of the 30th Asia and South Pacific Design Automation Conference}.\hskip 1em plus 0.5em minus 0.4em\relax ACM, 2025, pp. 614--621. [Online]. Available: \url{https://doi.org/10.1145/3658617.3697756}
\BIBentrySTDinterwordspacing

\bibitem{bridgingrtl}
J.~Thangellamudi and S.~M.~P. Dinakarrao, ``Bridging {RTL} and assertion generation with large language models,'' \emph{IEEE Design \& Test}, vol.~43, no.~3, pp. 5--13, 2026.

\bibitem{sby_docs}
\BIBentryALTinterwordspacing
{YosysHQ}, ``{SBY} documentation: Reference for {\texttt{.sby}} file format,'' Online documentation, accessed: Oct. 15, 2026. [Online]. Available: \url{https://symbiyosys.readthedocs.io/en/latest/reference.html}
\BIBentrySTDinterwordspacing

\bibitem{biere99bmc}
\BIBentryALTinterwordspacing
A.~Biere, A.~Cimatti, E.~M. Clarke, and Y.~Zhu, ``Symbolic model checking without {BDDs},'' in \emph{Tools and Algorithms for the Construction and Analysis of Systems}, ser. Lecture Notes in Computer Science, vol. 1579.\hskip 1em plus 0.5em minus 0.4em\relax Springer, 1999, pp. 193--207. [Online]. Available: \url{https://doi.org/10.1007/3-540-49059-0_14}
\BIBentrySTDinterwordspacing

\bibitem{beer2001vacuity}
I.~Beer, S.~Ben-David, C.~Eisner, and Y.~Rodeh, ``Efficient detection of vacuity in temporal model checking,'' \emph{Formal Methods in System Design}, vol.~18, pp. 141--163, 2001.

\bibitem{mutation_jia}
Y.~Jia and M.~Harman, ``An analysis and survey of the development of mutation testing,'' \emph{{IEEE} Transactions on Software Engineering}, vol.~37, no.~5, pp. 649--678, 2011.

\bibitem{assertllm2}
\BIBentryALTinterwordspacing
Y.~Wu, W.~Fang, J.~Wang, W.~Li, Z.~Guo, and Z.~Xie, ``{AssertLLM2}: A comprehensive {LLM} benchmark for assertion generation from design specifications,'' \emph{arXiv preprint arXiv:2605.27472}, 2026. [Online]. Available: \url{https://arxiv.org/abs/2605.27472v1}
\BIBentrySTDinterwordspacing

\bibitem{neuroassertion}
\BIBentryALTinterwordspacing
Z.~Yan, Z.~Zheng, and H.~Zhang, ``Coverage-driven {RTL} assertion generation with formal exploration and neuro-symbolic refinement,'' \emph{arXiv preprint arXiv:2608.18482}, 2026. [Online]. Available: \url{https://arxiv.org/abs/2608.18482v1}
\BIBentrySTDinterwordspacing

\bibitem{opencores_spi}
\BIBentryALTinterwordspacing
R.~Herveille, \emph{{SPI} Core Specifications}, OpenCores, Jan. 2003, revision 0.1. [Online]. Available: \url{https://opencores.org/ocsvn/simple_spi/simple_spi/trunk/doc/simple_spi.pdf}
\BIBentrySTDinterwordspacing

\bibitem{machsmt}
\BIBentryALTinterwordspacing
J.~Scott, A.~Niemetz, M.~Preiner, S.~Nejati, and V.~Ganesh, ``{MachSMT}: A machine learning-based algorithm selector for {SMT} solvers,'' in \emph{Tools and Algorithms for the Construction and Analysis of Systems}, ser. Lecture Notes in Computer Science, vol. 12652.\hskip 1em plus 0.5em minus 0.4em\relax Springer, 2021, pp. 303--325. [Online]. Available: \url{https://doi.org/10.1007/978-3-030-72013-1_16}
\BIBentrySTDinterwordspacing

\end{thebibliography}

\begin{IEEEbiographynophoto}{Ramesh Krishnamurthy} is a Postdoctoral Research Associate at the APRIL AI Hub, University of Edinburgh, Edinburgh, U.K. His research interests include AI-assisted formal verification, electronic design automation, and safety-critical systems verification. He received his Ph.D. degree in computer science from the University of Antwerp, Belgium. Contact him at rkrishn3@ed.ac.uk.
\end{IEEEbiographynophoto}

\begin{IEEEbiographynophoto}{Danial Chitnis} is a Lecturer at the University of Edinburgh, U.K. His research focuses on AI-assisted design and testing of integrated circuits and electronic systems. He received his D.Phil. degree in engineering science from the University of Oxford, U.K.
\end{IEEEbiographynophoto}

\begin{IEEEbiographynophoto}{Themis Prodromakis} (Senior Member, IEEE) holds the Regius Chair of Engineering at the University of Edinburgh, U.K., and is Director of the Centre for Electronics Frontiers. His research interests include memristive technologies, advanced computing architectures, and biomedical applications. He received his Ph.D. degree in electrical and electronic engineering from Imperial College London, U.K. He is a Fellow of the RSC, BCS, IET, and IOP.
\end{IEEEbiographynophoto}

\end{document}


\maketitle

This supplement provides experimental settings, detailed mutation results,
solver timings, and additional harness-refinement examples. Section~S8
identifies the code and data repository.

\section*{S1\quad Setup and conventions}

\begin{itemize}
\item \textbf{Tools and models.} Yosys 0.66 with SymbiYosys (SBY) and \texttt{smtbmc}; Yices
2.7.0, Bitwuzla 0.9.1, Z3 4.17.0, CVC5 1.3.4. Initial harness generation
used Claude Haiku 5.5 and GPT-6.2; the SPI CNS experiment used Claude
Sonnet 5.5.
\item \textbf{Mutation kill rates.} $\rhoeff = N_{\mathrm{K}}/(N_{\mathrm{K}}+N_{\mathrm{S}}+N_{\mathrm{T}})$,
where K, S, and T denote killed, surviving, and timed-out mutants. Invalid
mutants (including those that do not complete elaboration) are excluded.
Equivalent survivors and verification timeouts remain in the denominator.
The target is 85\%. The adjusted rate $\rhone$ excludes only survivors
proven equivalent to the original design.
\item \textbf{Mutants.} The main campaigns sample 20 mutants, or all available mutants
when the pool is smaller (11 for the cache and 16 for CRC), in round-robin order
across mutation classes. The new campaigns filter edits that cannot affect the
elaborated design, including comment-only, simulation-delay-only, and
preprocessor-inactive edits, before sampling. The SPI campaign uses a 240~s
limit per mutant; the per-design reports record the remaining limits.
\item \textbf{Runtime measurements.} Times are wall-clock seconds per SBY run
(with approximately 3--5~s of front-end overhead). T/O denotes no verdict
within the stated time limit.
\item \textbf{Timing conditions.} The SPI runs with a 120~s limit were collected separately.
Most other timings were collected by the first author on one host, with a
3,600~s limit for the non-SPI workloads, except for the uncapped Bitwuzla
run in workload 9 (Section~S5). Some timings were collected on different machines, and verification bounds
vary across workloads. Runtime comparisons are most meaningful for the same
workload on the same machine.
\end{itemize}

\section*{S2\quad Mutation-guided refinement on the six new designs}

Table~\ref{tab:s-rounds} summarizes the main mutation campaigns.
Table~\ref{tab:s-surv} explains why mutants survived or timed out.

\begin{table}[H]
\centering
\caption{Mutation-guided refinement results for the six additional designs. K, S, T,
and I denote killed, surviving, timed-out, and invalid mutants, respectively.
``Frozen'' denotes an unchanged initial harness.}
\label{tab:s-rounds}
\footnotesize
\begin{tabularx}{\textwidth}{@{}l l Y Y r r r r r r@{}}
\toprule
Design & Solver, $k$ & Pool (generated $\to$ kept) & Harness & Mutants & K & S & T & I & $\rhoeff$\\
\midrule
CRC & Yices, 20 & $16\to16$ & Frozen & 16 & 13 & 1 & 0 & 2 & 92.9\%\\
DarkRISCV & Yices, 20 & $80\to42$ & Frozen & 20 & 14 & 6 & 0 & 0 & 70.0\%\\
 & & (replacements) & Frozen & 6 & 6 & 0 & 0 & 0 & 100\%\\
 & & $191\to134$, stratified & Frozen & 20 & 9 & 11 & 0 & 0 & 45.0\%\\
Divider & Bitwuzla, 20 & $96\to83$ & Frozen & 20 & 9 & 11 & 0 & 0 & 45.0\%\\
 & & & Refinement v2 & 20 & 17 & 3 & 0 & 0 & 85.0\%\\
Cache & Bitwuzla, 20 & $11\to11$ & Frozen & 11 & 5 & 5 & 0 & 1 & 50.0\%\\
SPI & Bitwuzla, 80 & $96\to79$ & Frozen & 20 & 12 & 6 & 0 & 2 & 66.7\%\\
 & & & Refinement v2 & 20 & 15 & 3 & 0 & 2 & 83.3\%\\
 & & & Refinement v3 & 20 & 16 & 2 & 0 & 2 & 88.9\%\\
 & & & Refinement v4 (fixed RTL) & 20 & 16 & 2 & 0 & 2 & 88.9\%\\
AES-128 & Yices, 45 & $95\to93$ & Frozen & 20 & 8 & 6 & 1 & 5 & 53.3\%\\
\bottomrule
\end{tabularx}

\smallskip
\raggedright\footnotesize
CRC was audited with Yices at $k=20$, whereas Bitwuzla was fastest in the solver
study at $k=80$. Completed checks of the same encoding and bound should agree across solvers.
Equality flips dominated the first DarkRISCV pool, so we drew a second,
stratified sample. DarkRISCV runs use the \texttt{SLTIU} fix.
\end{table}

\begin{table}[H]
\centering
\caption{Survivor and timeout diagnoses for the main mutation campaigns.}
\label{tab:s-surv}
\small
\begin{tabularx}{\textwidth}{@{}l r Y@{}}
\toprule
Design & $\rhoeff$ & Survivors and timeouts, by diagnosis\\
\midrule
CRC & 92.9\% & 1: M010, argued equivalent by reasoning (extra output bit constant 0)\\
DarkRISCV & 70\%/45\% & 17 across both samples: 14 proven equivalent, 2 argued equivalent (reset-masked), 1 outside the specification (debug port)\\
Divider (round 2) & 85.0\% & 3: M069 proven equivalent; M026 and M028 argued equivalent (state re-encoding; differential simulation: 0 differences in 20,000)\\
Cache & 50.0\% & 5: structurally identical netlists\\
SPI (round 3) & 88.9\% & 2: 1 proven equivalent, 1 masked by the one-byte-in-flight assumption\\
AES-128 & 53.3\% & 7 (6 survivors, 1 timeout): 3 identical netlists (including the timeout), 4 reset-masked valid flags (differential simulation: 0 differences in 60,000 cycles)\\
\bottomrule
\end{tabularx}
\end{table}

\textbf{Equivalence evidence.} We used module-level equivalence checks
in Yosys (\texttt{equiv\_*}) and compared synthesized netlists. We also
used differential simulation to assess state re-encoding and reset-masked
flags visible only at the top level. For CRC M010, the equivalence argument
rests on reasoning alone. The cache netlists for M007 and M008 differ only
in the order of three continuous assignments. Simulation supports an
equivalence argument but does not prove it. Excluding the proven equivalent
survivor in SPI round 3 gives $\rhone=16/17=94.1\%$.

\textbf{Refinements.} We used the specification or a reference model to
revise the harness, then checked it on the baseline RTL before mutation
testing. All assertions passed and all cover goals were reached. SPI v4 uses the corrected RTL described in
Section~S3.

\begin{itemize}
\item \emph{Divider v2.} The initial harness did not check the quotient or require
progress. Version 2 adds assertions for the quotient sign (Q2), zero quotient
if and only if $|n|<|d|$ (Q3), the $|q|=1$ band (Q4, restricted to
$|d|\ge 2^{22}$ because of a known quotient defect below that range), and
completion within 16 cycles for $|d|\ge 2^{30}$ (P1). Runtime on the original
RTL with Bitwuzla at $k=20$ increased from 12~s to 44~s.
\item \emph{SPI.} See Section~S3.
\item \emph{CRC, DarkRISCV, cache, AES.} The initial campaigns identified no
harness gap requiring refinement.
\end{itemize}

\section*{S3\quad The SPI case in detail}

\textbf{Design and harness.} The case study uses the OpenCores \texttt{simple\_spi\_top}
and its \texttt{fifo4}. We fixed the initial harness before sampling mutants.
The original RTL passed on Bitwuzla at $k=80$ in 17~s. The generator produced
83 and 13 mutants for the two files, respectively. Filtering 17 delay-only
edits left a pool of 79, from which we sampled 20.

Table~\ref{tab:s-spi-surv} details the six round-1 survivors.

\begin{table}[H]
\centering
\caption{Round-1 SPI survivor diagnoses.}
\label{tab:s-spi-surv}
\small
\begin{tabularx}{\textwidth}{@{}l Y Y@{}}
\toprule
Mutant & Edit & Diagnosis\\
\midrule
M055 & divider condition \texttt{spe \& (\dots)} $\to$ \texttt{spe | (\dots)} & Clock counter wraps, the serial clock stalls and no transfer completes. Harness gap: no progress check.\\
FIFO M011 & \texttt{empty = (wp==rp) \& !gb} $\to$ \texttt{\dots | !gb} & Write FIFO always looks empty, no transfer starts. Harness gap: no progress check.\\
M023 & \texttt{spif} set to 1 while \texttt{spe}=0 & Status reads \texttt{0x85} after reset. A2 compared bits 3:0 only. Harness gap (datasheet \S3.3: reset value \texttt{0x05}).\\
M054 & \texttt{|clkcnt} $\to$ \texttt{\&clkcnt} & Masked by the rate assumption (at the fastest rate \texttt{clkcnt} is always 0).\\
M038 & \texttt{dwom = spcr[5]} $\to$ \texttt{spcr[4]} & \texttt{dwom} is never used. Proven equivalent.\\
FIFO M002 & \texttt{full = (wp==rp) \& gb} $\to$ \texttt{(wp!=rp) \& gb} & Masked by the one-byte-in-flight assumption. FIFO-full flags declared out of scope.\\
\bottomrule
\end{tabularx}
\end{table}

\needspace{12\baselineskip}
Table~\ref{tab:s-spi-rev} records the subsequent revisions.

\begin{table}[H]
\centering
\caption{SPI harness revisions and baseline runtimes (Bitwuzla, $k=80$).}
\label{tab:s-spi-rev}
\small
\begin{tabularx}{\textwidth}{@{}l Y r@{}}
\toprule
Version & Change & Baseline runtime\\
\midrule
v1 & Initial, frozen. & 17~s\\
v2 & A2: full-byte reset value \texttt{0x05}. A8: an accepted write reaches its 8th serial-clock rise within 20 cycles (16 for 8 clock periods at divide-by-2, plus 4 start-up). & 21~s\\
v3 & Rate assumption relaxed to SPR $\in\{00,01\}$ (divide by 2 or 4), the same value for every control write. A8 bound per rate: 20 or 36 cycles. The divide-by-4 transfer completes at step 35. & 30~s\\
v4 & Any legal rate in mode 0. No control-register write while a byte is in flight (W7). Rate-aware assumption (W5). A8 per rate. A9: status-flag clear on write of 1 (datasheet \S3.3.1). A10: half period of the serial clock per rate (\S3.5.2). All 17 covers reached. & 407~s (fixed RTL)\\
\bottomrule
\end{tabularx}
\end{table}

During v4 development, we corrected three harness timing issues: status-flag
read latency, received-data visibility at slow rates, and a rate change in
the last half period. A10 fails on the original, uncorrected RTL.

Table~\ref{tab:s-m023} compares the original and revised reset assertions
under the same assumptions.

\begin{table}[H]
\centering
\caption{Reset-assertion comparison on the original SPI design and M023.}
\label{tab:s-m023}
\small
\begin{tabular}{@{}lccc@{}}
\toprule
Reset assertion & Original & M023 & Outcome\\
\midrule
Four-bit (bits 3:0 of \texttt{0x05}) & pass, 18.44~s & pass, 17.69~s & survives\\
Full byte (\texttt{0x05}) & pass, 17.87~s & fail at step 2, 0.78~s & killed\\
\bottomrule
\end{tabular}
\end{table}

\textbf{Datasheet mismatch.} With the counter reloaded to $N$, the serial clock
toggles every $N+1$ cycles, so the divide ratio is $2(N+1)$. For
\texttt{ESPR/SPR} values 0010, 0100, and 0101, the public RTL divides by 8, 64,
and 16, and the datasheet (\S3.5.2) specifies 16, 8, and 64, respectively. The simulation testbench
\path{extended/sim/tb_spi_rates.v} confirmed the mismatch. The macro \texttt{SPI\_RATE\_FIX} enables the corrected table without
changing the default build. With the macro enabled, all twelve rates match
the datasheet and the mode-0 regression is unchanged. We used the corrected
build for the v4 results.

\section*{S4\quad Extension of the mutant generator}

The extended generator supports four additional mutation classes:\par
\texttt{case\_body\_swap}, \texttt{part\_select\_shift},
\texttt{bit\_select\_shift}, and \texttt{concat\_swap}. The generator excludes declarations and mutations already supported by the
main generator. We use the final harness, solver, and bound from each main
campaign, then repeat the SPI evaluation after further refinement
(Table~\ref{tab:s-extended}).

\begin{table}[H]
\centering
\caption{Mutation results with the extended generator.}
\label{tab:s-extended}
\small
\begin{tabularx}{\textwidth}{@{}l Y l r r r r r r r@{}}
\toprule
Design & Harness & Solver, $k$ & Pool & Audited & K & S & T & I & $\rhoeff$\\
\midrule
CRC & Frozen & Yices, 20 & 0 & 0 & -- & -- & -- & -- & no site\\
DarkRISCV & Frozen & Yices, 20 & 71 & 20 & 12 & 8 & 0 & 0 & 60.0\%\\
Divider & v2 & Bitwuzla, 20 & 15 & 15 & 15 & 0 & 0 & 0 & 100\%\\
Cache & Frozen & Bitwuzla, 20 & 120 & 20 & 18 & 0 & 0 & 2 & 100\%\\
SPI & v3 & Bitwuzla, 80 & 18 & 18 & 6 & 11 & 0 & 1 & 35.3\%\\
SPI & v4, fixed RTL & Bitwuzla, 80 & 18 & 18 & 11 & 4 & 2 & 1 & 64.7\%\\
AES-128 & Frozen & Yices, 45 & 101 & 20 & 19 & 0 & 0 & 1 & 100\%\\
\bottomrule
\end{tabularx}
\end{table}

Invalid mutants result from shifted indices on the left-hand side of port
lists or assignments that introduce multiple drivers (two for the cache and
one each for SPI and AES).

\textbf{Survivor diagnosis.}
\begin{itemize}
\item \emph{DarkRISCV (8).} All eight were proven equivalent: four shift part selects
within constants with identical slice values, two swap concatenations within
a repeated-bit sign-extension block, and two modify a block previously
proven inactive. A killed mutant served as a negative control for the
equivalence script.
\item \emph{SPI v3 (11).} Nine swap entries of the clock-divider table for
rates excluded by the v3 assumption (ten of twelve legal rates). X005 is
masked by the one-byte-in-flight assumption. X004 exposes a missing assertion
for the specified write-one-to-clear behavior of the interrupt flag, even
though the workload permits the write. A9 addresses this gap in v4.
\item \emph{SPI v4 (6 not killed).} X005 is masked by the one-byte assumption.
Five swap table entries for rates of divide-by-128 or slower: X013 to X015
survived and X016 and X017 timed out. These slow-rate transfers
require more than the 80-step bound.
\end{itemize}

\section*{S5\quad Solver-selection data}

\textbf{Metric definitions.} $D_{\mathrm{A}}$: fraction of arithmetic and
comparison cells. $D_{\mathrm{M}}$: fraction of multiplexer cells.
$W_{\mathrm{norm}}$: mean internal word width over 64.
$D_{\mathrm{R}}^{\mathrm{norm}}$: memory bits over $2^{20}$. $I_{\mathrm{C}}$:
port bits over wire bits. Counts come from \texttt{stat -json} after \texttt{proc}
and \texttt{opt}. The earlier study used the composite score $\chi=D_{\mathrm{A}}W+D_{\mathrm{M}}+D_{\mathrm{R}}/I_{\mathrm{C}}$;
the corresponding normalized value in the code is \texttt{CHI\_NORM}.
Table~\ref{tab:s-metrics} includes both for reference. The ordered rules
in Table~I of the article use the individual metrics.

\begin{table}[H]
\centering
\caption{Structural metrics and first applicable solver-selection rule. All six
designs receive a Yices recommendation.}
\label{tab:s-metrics}
\small
\begin{tabularx}{\textwidth}{@{}Y l r r r r r r r@{}}
\toprule
Design & Rule & $D_{\mathrm{A}}$ & $D_{\mathrm{M}}$ & $W_{\mathrm{norm}}$ & $D_{\mathrm{R}}^{\mathrm{norm}}$ & $I_{\mathrm{C}}$ & \texttt{CHI\_NORM} & Cells\\
\midrule
SPI & default & 0.199 & 0.255 & 0.031 & 0.0001 & 0.177 & 0.140 & 161\\
Divider & default & 0.042 & 0.087 & 0.125 & 0 & 0.378 & 0.106 & 818\\
Cache & 2 & 0.155 & 0.680 & 0.125 & 0.125 & 0.392 & 0.337 & 97\\
CRC (default/CRC-7) & 2 & 0.00 & 0.714/0.778 & 0.016/0.031 & 0 & 0.435/0.414 & 0.278/0.305 & 14/18\\
AES-128 & 5 & 0.00 & 0.087 & 0.25 & 0.39 & 0.486 & 0.174 & 1664\\
DarkRISCV & 2 & 0.253 & 0.422 & 0.328 & 0.001 & 0.047 & 0.319 & 154\\
\bottomrule
\end{tabularx}
\end{table}

\textbf{Measured timings.} Table~\ref{tab:s-timing} reports single-run
wall-clock measurements, with the lowest runtime in each row in bold.

\begin{table}[H]
\centering
\caption{Solver runtimes (seconds) for the eleven workloads. T/O denotes no verdict
within the applicable time limit; $>$3,600 denotes no verdict by 3,600~s.
The Bitwuzla run for workload 9 (AES free launch timing) had no time limit;
it completed in 5,544~s wall-clock time (4,299~s process time). The other
non-SPI entries use a 3,600~s limit.}
\label{tab:s-timing}
\small
\begin{tabularx}{\textwidth}{@{}c l Y r r r r r@{}}
\toprule
\# & Design & Workload & $k$ & Yices & Bitwuzla & Z3 & CVC5\\
\midrule
1 & SPI & Datasheet harness & 80 & T/O (120) & \textbf{15.5} & T/O & T/O\\
2 & Divider & Divisor not a power of two & 30 & 2,741 & \textbf{558} & $>$3,600 & $>$3,600\\
3 & Divider & Plus $|d|\ge 2^{22}$ & 30 & 189 & \textbf{99} & 2,141 & $>$3,600\\
4 & Cache & Full data-integrity check & 30 & T/O (3,600) & \textbf{2,063} & T/O & T/O\\
5 & Cache & History-free check & 20 & 40 & \textbf{5} & 196 & T/O\\
6 & CRC & 16-bit window & 80 & 370 & \textbf{14} & $>$3,600 & $>$3,600\\
7 & CRC & 8-bit window & 80 & 63 & \textbf{6} & 2,900 & T/O\\
8 & AES & Single launch, one vector & 45 & \textbf{19} & 511 & 47 & T/O\\
9 & AES & Free launch timing & 45 & 2,123 & 5,544 & \textbf{145} & T/O\\
10 & DarkRISCV & Reset operands & 80 & \textbf{6} & \textbf{6} & \textbf{6} & 76\\
11 & DarkRISCV & Symbolic operands & 80 & 11 & \textbf{6} & 12 & 64\\
\bottomrule
\end{tabularx}
\end{table}

Yices was fastest or tied in workloads 8 and 10 (two of eleven). Bitwuzla
was the outright fastest in eight and Z3 in one. Rule 2 applied to three designs, with
one tie. The default rule applied to two designs. Rule 5 applied to AES
and selected the fastest solver for one of its two workloads.
A separate divider run at $k=20$ gave close runtimes of 12.4~s and 13.1~s.
Seven completion runs used the same recorded host, tool versions, and 3,600~s limit. The initial SPI workload used a 120~s limit; a separate
Yices run completed in 960~s.

\needspace{14\baselineskip}
Table~\ref{tab:s-sensitivity} summarizes the effects of changing the
harness while retaining the same RTL.

\begin{table}[H]
\centering
\caption{Effect of harness changes on solver runtimes.}
\label{tab:s-sensitivity}
\small
\begin{tabularx}{\textwidth}{@{}l Y Y@{}}
\toprule
Design & Change & Effect\\
\midrule
Divider & add $|d|\ge 2^{22}$ & Yices runtime decreases by a factor of 14.5 and Bitwuzla by 5.6; Z3 completes. Fastest solver unchanged.\\
Cache & full history $\to$ history-free & Yices completes in 40~s instead of timing out. Fastest solver unchanged.\\
CRC & window 16 $\to$ 8 bits & Yices runtime decreases by a factor of 5.9 and Bitwuzla by 2.3. Fastest solver unchanged.\\
AES & single launch $\to$ free launch timing & Yices runtime increases by a factor of about 110, Bitwuzla by 11, and Z3 by 3. Z3 replaces Yices as the fastest solver.\\
\bottomrule
\end{tabularx}
\end{table}

Changing the harness can substantially increase the runtime difference
between Yices and Bitwuzla: approximately 90~s to 2,200~s
for the divider, 57~s to 356~s for CRC, 490~s to 3,400~s for AES, and 35~s
to more than 1,000~s for the cache. Relative differences vary by workload.

\textbf{Interpretation of structural metrics.} Constant lookup ROMs (200 S-box tables in AES) count
as memory. Submodule ports inflate $I_{\mathrm{C}}$ in hierarchical designs
(divider 0.378 against 0.063 at top level; AES 0.486 against 0.116).
$D_{\mathrm{A}}$ is near zero when arithmetic is implemented at gate level
(divider, CRC, AES). A small change in cell counts can substantially alter
fractional metrics for designs with only 14 to 18 cells.

\textbf{Refined harnesses.} For Table~\ref{tab:s-retiming}, we ran the solvers sequentially on the first
author's machine, with a 3,600~s limit per run. Each entry gives SBY
wall-clock / process time in seconds.

\begin{table}[H]
\centering
\caption{Solver runtimes for refined harnesses (seconds).}
\label{tab:s-retiming}
\small
\begin{tabular}{@{}lrrrrr@{}}
\toprule
Workload & $k$ & Yices & Bitwuzla & Z3 & CVC5\\
\midrule
Divider v2 & 20 & 2,813 / 2,706 & 46 / 45 & 732 / 731 & T/O\\
SPI v3 & 80 & 1,399 / 1,398 & 24 / 24 & T/O & T/O\\
SPI v4, corrected rate logic & 80 & T/O & 398 / 398 & T/O & T/O\\
\bottomrule
\end{tabular}
\end{table}

A local SPI v3 log records 1,374 / 1,373~s for Yices and 24 / 23~s for
Bitwuzla; a separate baseline run of the v4 harness on Bitwuzla took 407~s. The
article rounds these to about 1,400~s and about 400~s. The v4 time includes both
the corrected RTL and the wider workload.

\textbf{Experimental scope.} The eleven initial workloads cover six designs not used to develop the rules.
We had access to the RTL when preparing the harnesses. Most timings are from
single runs, so small runtime differences may reflect run-to-run variation.
Possible explanations for the observed solver performance include constant
folding in AES, multiplexers over constants in Z3, parity networks in CRC,
and array aliasing in the cache. Further investigation is needed to establish
their effects.

\needspace{16\baselineskip}
\section*{S6\quad Causal narrative synthesis: the SPI example}

\textbf{Protocol.} The prompt contained the failing assertion, the RTL edit, the
relevant RTL lines, selected waveform values, and the failing step from the
solver log. The prompt identified the edit and suggested that a signal could first
change at step 1. We used the first response from a separate session containing
only this prompt. We used Claude Sonnet 5.5, updating the Sonnet 4.6 model
specified in the original protocol. Table~\ref{tab:s-cns} summarizes the assessment.

\begin{table}[H]
\centering
\caption{Trace-based assessment of the CNS explanation for M023.}
\label{tab:s-cns}
\small
\begin{tabularx}{\textwidth}{@{}l Y@{}}
\toprule
Criterion & Assessment against the RTL and the waveform\\
\midrule
Step & Exact. The reply separates the flag change at step 1 from the assertion failure at step 2. The prompt supplied the latter.\\
Signals & Correct. With \texttt{spe}=0, \texttt{spif} rises to 1 and drives bit 7 of \texttt{spsr}. The registered read of address 1 returns \texttt{dat\_o}=\texttt{0x85} at step 2, and the expected byte is \texttt{0x05}.\\
Mechanism & Correct. The mutation changes the constant assigned in the disabled branch. The reply chose \texttt{overflow\_flag\_error} as the nearest listed class and stated that none fits. No arithmetic overflow occurs, so the label is inexact.\\
Unsupported claims & None in the causal account.\\
\bottomrule
\end{tabularx}
\end{table}

This worked example complements the earlier quantitative CNS evaluation.
The example also motivates a ``none fits'' category in the failure taxonomy.

\section*{S7\quad Additional harness-refinement examples}

We also applied harness refinement to the I$^2$C master and a synchronous
FIFO. For each comparison, we check the original RTL and use the same mutants,
solver, bound, and timeout before and after refinement
(Table~\ref{tab:s-extra}). All audits used SBY in BMC mode with a 180~s
limit per run, including the original RTL and each mutant. Cover runs
used a 180~s limit, except for the full-byte I$^2$C program (600~s).
I$^2$C used Yices at bounds 64 and 320; the FIFO used Bitwuzla at bound 12,
including the four-entry control.

\begin{table}[H]
\centering
\caption{Additional mutation-guided harness refinements. Baseline and revised entries report killed mutants over evaluated mutants.}
\label{tab:s-extra}
\small
\begin{tabularx}{\textwidth}{@{}l l l r r Y@{}}
\toprule
Design & Workload & Bound & Baseline & Revised & Revision\\
\midrule
I$^2$C master & short program & 64 & 1/9 & 7/9 & Prescaler readback and transfer-in-progress checks from the specification.\\
I$^2$C master & full byte & 320 & 1/9 & 8/9 & Adds a status poll and a completion-interrupt check.\\
Generic FIFO & 12-step check & 12 & 7/10 & 9/10 & Admits a legal synchronous reset after startup.\\
\bottomrule
\end{tabularx}
\end{table}

The short and long I$^2$C programs detect different subsets of the nine edits.
The extra status read shifts the sampling cycle of the transfer-in-progress
check, so M004 survives the longer program. Detecting FIFO mutant M018
requires different pointer wrap bits, which a 65,536-entry instance cannot
produce in 12 steps. A separate four-entry instance detects it at step 5.
The primary score remains 9/10. An initial cover search on the long I$^2$C
program reached its 180~s limit; the cover limit was then increased to 600~s. The I$^2$C
specification (revision 0.9) supplied the reset values and register behavior.

\section*{S8\quad Artifacts and provenance}

The framework code and experimental data are available at
\url{https://github.com/eelab-dev/EEdigits}. The per-design campaign reports
record the mutant sets, harness revisions, solver settings, and outcomes
summarized here. The SPI clock-rate simulation uses
\path{extended/sim/tb_spi_rates.v}; the \texttt{SPI\_RATE\_FIX}
macro selects the corrected clock-divider table. Sections~S1 and S5 record
the tool versions and timing conventions used in this supplement.